\documentclass[11pt]{article}

\usepackage[margin=1in]{geometry}
\usepackage{amsmath,amssymb,amsthm,mathtools}
\usepackage{thmtools,thm-restate}
\makeatletter
\@ifundefined{newcounteralias}{}{%
 \renewcommand\thmt@autorefsetup{%
  \@xa\def\csname\thmt@envname autorefname\@xa\endcsname\@xa{\thmt@thmname}%
 }%
}
\makeatother
\usepackage[T1]{fontenc}
\usepackage{microtype}
\usepackage{enumitem}
\usepackage{booktabs}
\usepackage{xcolor}
\usepackage{hyperref}
\usepackage{nicefrac}
\usepackage{csquotes}
\usepackage[nameinlink,capitalise]{cleveref}
\usepackage[backend=biber,style=alphabetic,maxbibnames=99]{biblatex}
\usepackage{tikz,pgfplots}
\usetikzlibrary{arrows.meta,backgrounds,fit}
\pgfplotsset{compat=1.18}

\hypersetup{
 colorlinks=true,
 linkcolor=blue!60!black,
 citecolor=blue!60!black,
 urlcolor=blue!60!black
}

\newtheorem{theorem}{Theorem}[section]
\newtheorem{lemma}[theorem]{Lemma}

\newtheorem{corollary}[theorem]{Corollary}

\theoremstyle{definition}
\newtheorem{definition}[theorem]{Definition}
\theoremstyle{remark}
\newtheorem{remark}[theorem]{Remark}

\newcommand{\OPT}{\mathrm{OPT}}
\newcommand{\LP}{\mathrm{LP}}
\newcommand{\asp}{\operatorname{asp}}
\newcommand{\gain}{\operatorname{gain}}

\newcommand{\R}{\mathbb{R}}
\newcommand{\Q}{\mathbb{Q}}

\title{Breaking the Factor-Two Barrier for Bounded-Cost\\Weighted Two-Edge-Connected Spanning Subgraph}
\author{Felix Hommelsheim\thanks{Emails: \texttt{\{\href{mailto:hommelsheim@cs.uni-koeln.de}{hommelsheim}, \href{mailto:kollenberg@cs.uni-koeln.de}{kollenberg}\}@cs.uni-koeln.de}.
Funded by the Deutsche Forschungsgemeinschaft (DFG, German Research Foundation)---Project Number 573939419.} \\
University of Cologne
\and
Joel Kollenberg$^*$\\
University of Cologne}
\date{}

\begin{document}
\maketitle

\begin{abstract}
The minimum-cost 2-edge-connected spanning subgraph problem on undirected graphs asks for the cheapest spanning network that remains connected after any single edge failure. Khuller and Vishkin (STOC 1992, J.~ACM 1994) gave the first polynomial-time $2$-approximation for the weighted problem. Jain's iterative rounding (FOCS 1998, Combinatorica 2001) subsequently achieved the same factor for the more general survivable network design problem. For weighted 2-edge-connected spanning subgraphs with general nonnegative costs, the factor of $2$ has remained unimproved for more than three decades.

We give a polynomial-time approximation algorithm that improves on this guarantee when all edge costs are strictly positive and have a bounded aspect ratio. Specifically, if the ratio between the largest and smallest edge cost is at most $M$, our approximation factor is
$
 2-\tfrac{1}{5M+3}.
$
The guarantee holds relative to the standard cut LP relaxation.
Thus, every fixed bound on the cost aspect ratio admits a constant approximation factor strictly below $2$.

Our approach turns the structure of an optimal basic feasible solution of the cut relaxation into a saving over factor $2$. Either the variables above $\nicefrac{1}{2}$ yield a direct saving through Jain's algorithm, or we can construct a low-cost feasible half-integral solution, whose values lie in $\{0,\nicefrac{1}{2},1\}$, and apply a $\nicefrac{5}{3}$ rounding theorem from Azevedo. The key step repairs the cuts violated by half-integral rounding; the sparsity of basic feasible solutions and the bounded cost aspect ratio control the repair and rounding costs.
\end{abstract}

\section{Introduction}

The weighted Two-Edge-Connected Spanning Subgraph problem (weighted $2$ECSS) is among the most fundamental (survivable) network design problems.
Given an undirected graph $G=(V,E)$ with a nonnegative edge cost vector $c \in \R_{\geq 0}^E$, the goal is to find a minimum-cost subset $H\subseteq E$ for which $(V,H)$ is 2-edge-connected. 
A graph is \emph{2-edge-connected} if it is connected and remains connected after deleting any single edge.
In this paper, we focus on instances where all edge costs are strictly positive and have a bounded \emph{aspect ratio}
\[
 \asp(c):=\frac{\max_{e\in E}c_e}{\min_{e\in E}c_e}.
\]

Frederickson and J{\'a}J{\'a}~\cite{FredericksonJaja1981} gave an early 3-approximation for the weighted $2$ECSS problem obtained through connectivity augmentation. 
Khuller and Vishkin~\cite{KhullerVishkin1994} made the central improvement for general weighted $2$ECSS. Their approach first established an approximation factor of $2$ using directed branching algorithms, and it extends to weighted $k$-edge-connected spanning subgraphs.
For arbitrary costs, the classical iterative-rounding theorem of Jain~\cite{Jain2001} gives a factor-$2$ approximation as a special case of survivable network design. In contrast, the unweighted problem admits substantially better approximation factors \cite{GargGrandoniJabalAmeli2023,KobayashiNoguchi2023,BoschCalvoEtAl2025,HommelsheimLindermayrLiu2026}.
For general survivable network design, no approximation factor below $2$ is known. For weighted $2$ECSS, this barrier has stood since Khuller and Vishkin's work~\cite{KhullerVishkin1994} in the early 1990s. 
Recent work explicitly notes that weighted 2ECSS remains at approximation factor $2$, even in the bounded-cost setting~\cite{NeuwohnerSilinaZlatin2026}.
We resolve this bounded-cost case by giving a polynomial-time approximation algorithm with guarantee strictly below $2$ for every fixed bound on the positive cost aspect ratio.

\begin{restatable}[Main theorem]{theorem}{main}\label{thm:main-intro}
Let $G=(V,E)$ be a simple undirected $2$-edge-connected graph
with at least three vertices, and let $c\in\Q_{>0}^E$
satisfy $\asp(c)\le M$. There is a polynomial-time algorithm for weighted $2$ECSS with approximation ratio
\[
 2-\frac{1}{5M+3}.
\]
 In particular, for every fixed bound $M$ on the cost aspect ratio, weighted $2$ECSS admits a constant approximation factor strictly smaller than $2$. Moreover, the approximation guarantee is with respect to the optimal value of the LP relaxation.
\end{restatable}

The running time is polynomial in the input size, including the binary encoding length of the edge costs; $M$ need not be fixed.

We start from an optimal basic feasible solution of the cut LP and construct two candidate subgraphs. Algorithm A preselects the edges whose LP values exceed $\nicefrac{1}{2}$ and uses Jain's algorithm~\cite{Jain2001} to complete them; the resulting saving is measured by $\gain(x)$, and the solution has cost at most $2\LP - \gain(x)$. 
Algorithm B handles the complementary case by rounding fractional values to $\nicefrac{1}{2}$, which may yield an infeasible solution, but we can repair the violated cuts because their shores form an uncrossable family. 
Basic-solution sparsity and the bounded cost aspect ratio give a feasible half-integral vector of cost at most $\LP+M\gain(x)$. We then apply a $\nicefrac{5}{3}$ rounding theorem by Azevedo~\cite{Azevedo2024} to obtain the solution for Algorithm~B of cost at most $\nicefrac{5}{3} (\LP+M\gain(x))$. Returning the cheaper of the two solutions gives the claimed ratio.

\subsection{Related work}\label{sec:related-work}

Weighted $2$ECSS has been studied since the early work of
Frederickson and J{\'a}J{\'a}~\cite{FredericksonJaja1981}.
Khuller and Vishkin~\cite{KhullerVishkin1994} gave a
factor-$2$ approximation, and Jain~\cite{Jain2001} obtained
the same guarantee for the more general survivable network
design problem: given an undirected graph $G = (V, E)$, edge costs $c \in \R_{\geq 0}^E$, and a connectivity requirement $r(u, v)$ for every vertex pair $u, v \in V$, compute a minimum-cost subgraph of $G$ containing at least $r(u, v)$ edge-disjoint paths between every pair $u, v$.
A constant approximation factor below $2$
for arbitrary nonnegative edge costs remains open.
Primal-dual approaches have also been developed for these
problems~\cite{WGMV1995,gabow1998}; a recent preprint by
Danciu and Ibrahimpur~\cite{DanciuIbrahimpur2026} improves
the guarantee of a single-phase primal-dual algorithm for
weighted $2$ECSS, without improving the general factor $2$.

A complementary line of work allows an additive loss in edge
connectivity while keeping the cost at most the optimum of the
standard cut LP for the original requirement $k$.
Hershkowitz, Klein, and
Zenklusen~\cite{HershkowitzKleinZenklusen2025} obtained
$(k-10)$-edge-connectivity, improved to $k-4$ by Nutov and
Cohen~\cite{NutovCohen2025}.
Kumar and Swamy~\cite{KumarSwamy2025} and, independently,
Nutov~\cite{Nutov2025Bicriteria} further improved the guarantee
to $(k-2)$-edge-connectivity for even $k$ and
$(k-3)$-edge-connectivity for odd $k$, still at cost at most
the original cut-LP optimum.
In a recent preprint, Fu, Klein, and Koh~\cite{FuKleinKoh2026}
show how to round any feasible fractional $3$-edge-connected
solution to a $2$-edge-connected spanning subgraph without
increasing its cost or using any edge more than once.

For unweighted $2$ECSS, a long line of work has obtained
substantially better approximation
guarantees~\cite{SeboVygen2014,HunkenschroderVempalaVetta2019,
GargGrandoniJabalAmeli2023,KobayashiNoguchi2023}.
Bosch-Calvo et al.~\cite{BoschCalvoEtAl2025} obtained a
$\nicefrac{5}{4}$-approximation, subsequently improved to
$\nicefrac{5}{4}-\eta$ for a constant $\eta\ge10^{-6}$ by
Hommelsheim, Lindermayr, and
Liu~\cite{HommelsheimLindermayrLiu2026}. Recent preprints by Jabal Ameli~\cite{JabalAmeli2026} and Noguchi and Terao~\cite{NoguchiTerao2026} further improve the approximation ratio to $\nicefrac{59}{48} + \varepsilon$ for every fixed $\varepsilon > 0$.
This guarantee combines Jabal Ameli's augmentation algorithm~\cite{JabalAmeli2026} with
the PTAS of Noguchi and Terao~\cite{NoguchiTerao2026} for minimum 2-edge covers having no
triangle or 4-cycle components.
Applying an unweighted $\alpha$-approximation to costs in
$[1,M]$ gives an $\alpha M$-approximation, which improves
on $2$ only when $M<2/\alpha$. Our guarantee is strictly
below $2$ for every fixed $M$.

Our rounding argument builds on Azevedo's
$\nicefrac{5}{3}$ theorem for half-integral $2$ECSS
solutions~\cite{Azevedo2024}, which uses the laminar-cover
coloring theorem of Cheriyan, Jord\'an, and
Ravi~\cite{CheriyanJordanRavi1999}.
To construct a suitable half-integral solution, we repair
the violated cuts using the factor-$2$ primal-dual algorithm
of Williamson et al.~\cite{WGMV1995} for covering an
uncrossable family of shores. Nutov~\cite{Nutov2023}
extends this covering framework to semi-uncrossable families.

Bounded costs have also proved useful in augmentation
problems. These problems start with prescribed free edges
and charge only for additional edges, called links.
For weighted Tree Augmentation, Adjiashvili~\cite{Adjiashvili2019}
first obtained a guarantee below $2$ for each fixed bound
on the positive link-cost aspect ratio.
Fiorini et al.~\cite{FioriniEtAl2018} improved the guarantee
under the same assumption using a strengthened LP.
Other work studies LP relaxations and their integrality
gaps~\cite{KortsarzNutov2018LP,Nutov2021Tree}.
Traub and Zenklusen~\cite{TraubZenklusen2025} later obtained
a better-than-$2$ guarantee for arbitrary link costs
through local search; Cohen-Addad et
al.~\cite{CohenAddadEtAl2026} subsequently gave a randomized
$1.49$-approximation by rounding a stronger LP.
Unlike our setting, the prescribed edges in these
augmentation problems have cost zero.

The unit-cost Tree Augmentation problem has an extensive
approximation literature~\cite{Nagamochi2003,EvenEtAl2009,
KortsarzNutov2016,CheriyanGao2018Stemless,CheriyanGao2018,
GrandoniKalaitzisZenklusen2018,CecchettoTraubZenklusenJournal}.
Further results concern trees of constant
radius~\cite{CohenNutov2013}, leaf-to-leaf
instances~\cite{CecchettoTraubZenklusen2024Leaf}, and
connectivity augmentation beyond
trees~\cite{ByrkaGrandoniJabalAmeli2023,
TraubZenklusen2023Connectivity}.
Better-than-$2$ approximations are also known for unit-cost
Forest Augmentation~\cite{GrandoniJabalAmeliTraub2022},
bounded-length Path
Augmentation~\cite{Hommelsheim2026BoundedPath}, and
Matching Augmentation~\cite{CheriyanEtAl2020Matching,
CheriyanEtAl2023Matching,GargHommelsheimMegow2023}.
Matching Augmentation also provides a related LP-based
approach. Bamas, Drygala, and
Svensson~\cite{BamasDrygalaSvensson2022} gave an algorithm
with a guarantee strictly below $2$ relative to the
standard cut LP. Azevedo~\cite{Azevedo2024} improved the analysis of the same algorithm.
A recent preprint by Alimi and
M{\"o}mke~\cite{AlimiMoemke2026} sharpens its analysis
using bounds on fractional support.
Such LP-relative guarantees are distinct from the smaller
approximation factors established against the integral
optimum.

\section{Preliminaries}\label{sec:prelim}

Let $G=(V,E)$ be a finite simple undirected graph with $n=|V|$. We assume $n \geq 3$ and that $G$ itself is 2-edge-connected; otherwise, the instance is infeasible, and this can be detected in polynomial time. Internal contractions may create parallel edges; all arguments involving the contracted auxiliary graphs allow multigraphs.

Throughout the algorithms and their analysis, $c$ denotes the original positive edge costs divided by their minimum. We assume rational edge costs to state polynomial running times in the standard binary input model; the approximation analysis applies to arbitrary positive real costs. Let $M \geq 1$ be any upper bound on their aspect ratio. The normalized costs satisfy
\begin{equation}\label{eq:bounded-costs}
 1 \leq c_e \leq M
\end{equation}
for all $e \in E$. Scaling all costs by the same positive factor preserves optimal solutions and approximation ratios. 
Let $\OPT$ denote the minimum cost of a 2-edge-connected
spanning subgraph of $G$ under the normalized costs.
All cost-weighted quantities below use these normalized costs,
so every approximation guarantee also holds for the original costs.

For a vertex set $S\subseteq V$, called a \emph{shore}, let
\[
 \delta_G(S):=\{uv\in E: |\{u,v\}\cap S|=1\}
\]
denote the corresponding \emph{cut}, which is an edge set. The term \enquote{cut} is used in the literature for both a vertex set and its associated edge set. Since our arguments involve operations on both, we distinguish them explicitly. The complementary shores $S$ and $V\setminus S$ define the same cut. Two shores \emph{cross} if they intersect and neither contains the other. An edge crosses a shore $S$ if it belongs to $\delta_G(S)$. We omit the subscript when the graph is clear. A family is \emph{laminar} if every pair is disjoint or nested. For $x\in\R^E$ and an edge set $A\subseteq E$, write $x(A):=\sum_{e\in A}x_e$ and $c(A):=\sum_{e\in A}c_e$. Let $\chi^A$ denote the characteristic vector of $A$.

The standard $2$ECSS cut relaxation is
\begin{equation}\label{eq:2ec-lp}
\begin{aligned}
 \text{minimize}\quad & c^\top x\\
 \text{subject to}\quad
 &x(\delta(S))\geq 2, && \forall S \in 2^V, \emptyset\neq S\subsetneq V,\\
 &0\le x_e\leq 1, && \forall e\in E.
\end{aligned}
\end{equation}
Let
\[
 P_{2\mathrm{EC}}(G):=\left\{x\in[0,1]^E:x(\delta(S))\ge2\text{ for all }\emptyset\neq S\subsetneq V\right\}.
\]
Every incidence vector of a 2-edge-connected spanning subgraph belongs to $P_{2\mathrm{EC}}(G)$, so the optimum LP value is a lower bound on $\OPT$.

We use an optimal \emph{basic feasible} solution $x$ of \eqref{eq:2ec-lp}, i.e., a vertex of the polytope defined by the constraints in \eqref{eq:2ec-lp}. The LP can be solved in polynomial time using a minimum-cut
separation oracle: for $x\in[0,1]^E$, a violated cut constraint
exists if and only if the global minimum cut with capacities
$x_e$ has value less than $2$. Standard separation--optimization
equivalence therefore permits polynomial-time optimization
over $P_{2\mathrm{EC}}(G)$~\cite{Schrijver2003}.

After obtaining the optimum value $\LP$, restrict to the optimum face $c^\top x=\LP$. Fix an ordering of the edges and, one variable at a time, optimize that variable over the current face and add an equality fixing it to its optimum value. Each step is another polynomial-time LP optimization using the same separation oracle, and after at most $|E|$ steps the remaining face is a singleton. Since each step selects a face of the preceding polytope, this singleton is an optimal basic feasible solution of $P_{2\mathrm{EC}}(G)$.

Fix an optimal basic feasible solution $x$ of \eqref{eq:2ec-lp} and write
\[
 \LP:=c^\top x.
\]
Then
\[
 \LP\le\OPT.
\]
Let $E_{(0,1)}:=\{e\in E:0<x_e<1\}$ be the set of fractional edges and partition the positive variables according to their LP value:
\begin{align*}
 E_{(0,\nicefrac{1}{2})}&:=\{e\in E:0<x_e< \nicefrac{1}{2}\},\\
 E_{\nicefrac{1}{2}}&:=\{e\in E:x_e= \nicefrac{1}{2}\},\\
 E_{(\nicefrac{1}{2},1)}&:=\{e\in E: \nicefrac{1}{2}<x_e<1\},\\
 E_1&:=\{e\in E:x_e=1\}.
\end{align*}
For the variables above and below $\nicefrac{1}{2}$, define their total deviations from $\nicefrac{1}{2}$ by
\begin{align*}
 \Delta_{(0,\nicefrac{1}{2})}
 &:=\sum_{e\in E_{(0,\nicefrac{1}{2})}}\left(\frac12-x_e\right),
 &\Delta_{(\nicefrac{1}{2},1)}
 &:=\sum_{e\in E_{(\nicefrac{1}{2},1)}}\left(x_e-\frac12\right), \\
 \Delta^c_{(0,\nicefrac{1}{2})}
 &:=\sum_{e\in E_{(0,\nicefrac{1}{2})}}c_e\left(\frac12-x_e\right),
 &\Delta^c_{(\nicefrac{1}{2},1)}
 &:=\sum_{e\in E_{(\nicefrac{1}{2},1)}}c_e\left(x_e-\frac12\right).
\end{align*}
The superscript $c$ always denotes the cost-weighted version of the corresponding deviation. Finally, define the \emph{gain}
\begin{equation}\label{eq:gain}
 \gain(x):=c(E_1)+2\Delta^c_{(\nicefrac{1}{2},1)}.
\end{equation}
The interpretation is simple: compared with paying twice the LP value, selecting an integral edge once saves $c_e$, while selecting an edge with $x_e>\nicefrac{1}{2}$ once rather than paying $2c_ex_e$ saves
\[
 2c_ex_e-c_e=2c_e\left(x_e-\frac12\right).
\]
Thus \eqref{eq:gain} measures exactly the total saving available from preselecting all edges whose LP value exceeds $\nicefrac{1}{2}$.

\section{Overview}\label{sec:overview}

Our starting point is the optimal basic feasible solution $x$ fixed in the preliminaries. We construct two 2-edge-connected spanning subgraphs from this same vector and return the cheaper one. Both guarantees depend on $\gain(x)$, but in opposite ways: a large gain helps Algorithm A, while a small gain keeps the cost of Algorithm B close to $\nicefrac{5}{3}$ times the LP value. The algorithms need not decide in advance which situation occurs. We run both; the distinction between large and small gain is used only in the analysis. The common LP lower bound lets us compare the guarantees directly, even though the two constructions invoke different rounding procedures.

\paragraph{Algorithm A: turn large LP values into a saving.}
Jain's algorithm~\cite{Jain2001} repeatedly solves a residual LP, selects an edge whose value is at least $\nicefrac{1}{2}$, and updates the remaining requirements. Selecting such an edge costs at most twice its current LP contribution, yielding the factor-$2$ guarantee. For an edge with $x_e>\nicefrac{1}{2}$, selecting it costs
$c_e$ instead of the factor-$2$ budget $2c_ex_e$, saving
$c_e(2x_e-1)$. Algorithm A preselects these edges, whose
total saving is $\gain(x)$. Since $0\le\gain(x)\le\LP$,
the ratio $\gain(x)/\LP$ measures this saving relative
to the LP lower bound.

To complete the preselected set, assign its edges temporary
cost zero and leave all other costs unchanged. Run Jain's
algorithm with these modified costs $c'$, then add the
preselected edges to its output to obtain $H_A$.
The original vector $x$ remains feasible for the modified LP,
so its optimum is at most $(c')^\top x$. Jain's LP-relative
guarantee, together with the original cost of the preselected
edges, gives
\[
 c(H_A)
 \le \sum_{e:x_e>\nicefrac{1}{2}}c_e
    +2\sum_{e:x_e\le\nicefrac{1}{2}}c_ex_e
 =2\LP-\gain(x).
\]

Here $x$ always denotes the original solution; the fractional
solutions computed by Jain's algorithm may differ. An edge
with $x_e=\nicefrac{1}{2}$ gives no saving and is left to the
completion subroutine. This argument applies to any feasible
$x$; basicness and the bounded cost aspect ratio are needed
only for Algorithm B.

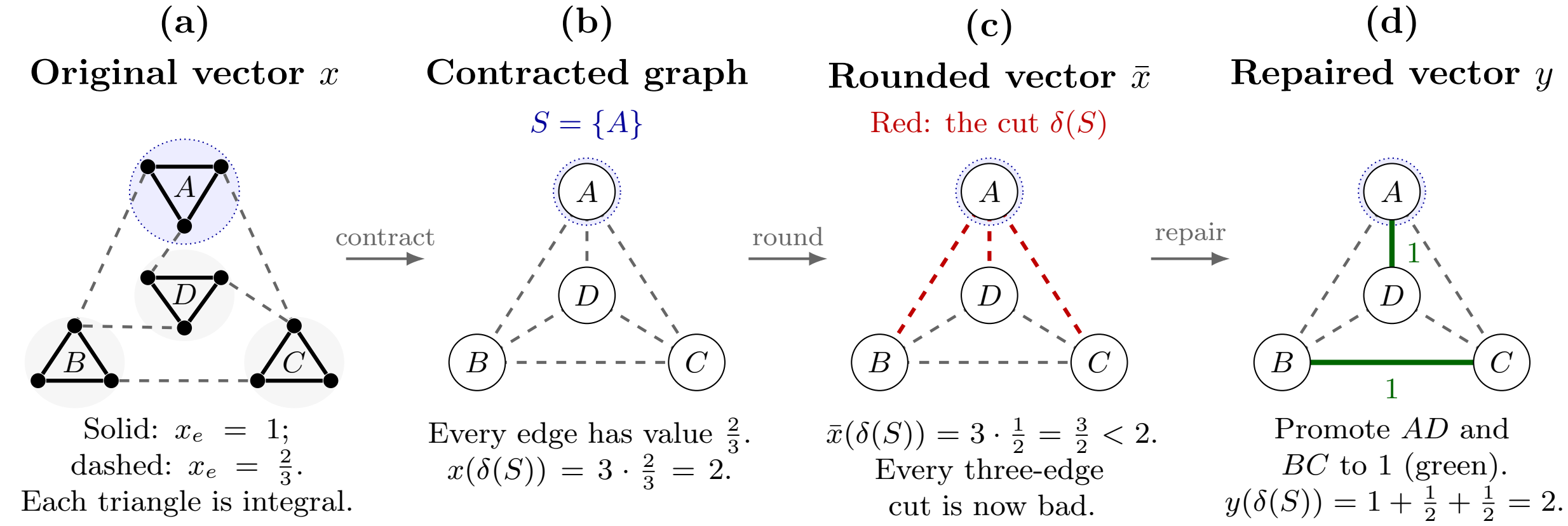
\begin{figure}
  \centering
  \resizebox{\linewidth}{!}{%
    \begin{tikzpicture}[
      x=.65cm,y=.65cm,font=\footnotesize,
      vertex/.style={circle,fill=black,inner sep=1.6pt},
      supervertex/.style={circle,draw=black,fill=white,minimum size=6mm,inner sep=0pt},
      integral/.style={black,line width=1.2pt},
      fractional/.style={gray!80!black,dashed,line width=.9pt},
      bad/.style={red!75!black,dashed,line width=1.2pt},
      repaired/.style={green!40!black,line width=1.6pt},
      shore/.style={draw=blue!60!black,fill=blue!7,densely dotted},
      transformationarrow/.style={-{Latex[length=2mm]},thick,gray!80!black},
    ]
    \begin{scope}
      \node[font=\bfseries,align=center,text width=3.45cm] at (0,4.75) {(a)\\[2pt]Original vector $x$};
      \filldraw[shore] (0,2.4) ellipse[x radius=.9,y radius=.86];
      \foreach \X/\Y in {-1.8/-.4,1.8/-.4,0/.7}
        \fill[gray!7] (\X,\Y) ellipse[x radius=.82,y radius=.75];
      \node[vertex] (a1) at (-.6,2.81) {};
      \node[vertex] (a2) at (.6,2.81) {};
      \node[vertex] (a3) at (0,1.835) {};
      \node[vertex] (b1) at (-2.4,-.7) {};
      \node[vertex] (b2) at (-1.2,-.7) {};
      \node[vertex] (b3) at (-1.8,.2) {};
      \node[vertex] (c1) at (1.2,-.7) {};
      \node[vertex] (c2) at (2.4,-.7) {};
      \node[vertex] (c3) at (1.8,.2) {};
      \node[vertex] (d1) at (-.6,.99) {};
      \node[vertex] (d2) at (.6,.99) {};
      \node[vertex] (d3) at (0,.165) {};
      \foreach \p/\q/\r in {a1/a2/a3,b1/b2/b3,c1/c2/c3,d1/d2/d3}
        \draw[integral] (\p)--(\q) (\q)--(\r) (\r)--(\p);
      \foreach \p/\q in {a1/b3,a2/c3,a3/d1,b2/c1,b3/d3,c3/d2}
        \draw[fractional] (\p)--(\q);
      \node at (0,2.48) {$A$};
      \node at (-1.8,-.4) {$B$};
      \node at (1.8,-.4) {$C$};
      \node at (0,.72) {$D$};
      \node[align=center,text width=3.65cm,anchor=north] at (0,-1.1)
        {Solid: $x_e=1$; dashed: $x_e=\frac23$.\\
         Each triangle is integral.};
    \end{scope}
    \begin{scope}[shift={(6.6,0)}]
      \node[font=\bfseries,align=center,text width=3.45cm] at (0,4.75) {(b)\\[2pt]Contracted graph};
      \filldraw[shore] (0,2.4) circle[radius=.55];
      \coordinate (A) at (0,2.4);
      \coordinate (B) at (-1.8,-.4);
      \coordinate (C) at (1.8,-.4);
      \coordinate (D) at (0,.7);
      \foreach \p/\q in {A/B,A/C,A/D,B/C,B/D,C/D}
        \draw[fractional] (\p)--(\q);
      \foreach \p in {A,B,C,D} \node[supervertex] at (\p) {$\p$};
      \node[blue!60!black] at (0,3.5) {$S=\{A\}$};
      \node[align=center,text width=3.65cm,anchor=north] at (0,-1.1)
        {Every edge has value $\frac23$.\\
         $x(\delta(S))=3\cdot\frac23=2$.};
    \end{scope}
    \draw[transformationarrow] (2.65,1.3)--node[above,font=\scriptsize]{contract}(3.95,1.3);
    \begin{scope}[shift={(13.2,0)}]
      \node[font=\bfseries,align=center,text width=3.45cm] at (0,4.75) {(c)\\[2pt]Rounded vector $\bar x$};
      \filldraw[shore] (0,2.4) circle[radius=.55];
      \coordinate (A) at (0,2.4);
      \coordinate (B) at (-1.8,-.4);
      \coordinate (C) at (1.8,-.4);
      \coordinate (D) at (0,.7);
      \foreach \p/\q in {B/C,B/D,C/D} \draw[fractional] (\p)--(\q);
      \foreach \p/\q in {A/B,A/C,A/D} \draw[bad] (\p)--(\q);
      \foreach \p in {A,B,C,D} \node[supervertex] at (\p) {$\p$};
      \node[red!75!black] at (0,3.5)
        {Red: the cut $\delta(S)$};
      \node[align=center,text width=3.65cm,anchor=north] at (0,-1.1)
        {$\bar x(\delta(S))=3\cdot\frac12=\frac32<2$.\\
         Every three-edge cut is now bad.};
    \end{scope}
    \begin{scope}[shift={(19.8,0)}]
      \node[font=\bfseries,align=center,text width=3.45cm] at (0,4.75) {(d)\\[2pt]Repaired vector $y$};
      \filldraw[shore] (0,2.4) circle[radius=.55];
      \coordinate (A) at (0,2.4);
      \coordinate (B) at (-1.8,-.4);
      \coordinate (C) at (1.8,-.4);
      \coordinate (D) at (0,.7);
      \foreach \p/\q in {A/B,A/C,B/D,C/D} \draw[fractional] (\p)--(\q);
      \foreach \p/\q in {A/D,B/C} \draw[repaired] (\p)--(\q);
      \foreach \p in {A,B,C,D} \node[supervertex] at (\p) {$\p$};
      \node[green!40!black,anchor=west] at (.03,1.4) {$1$};
      \node[green!40!black,anchor=north] at (0,-.47) {$1$};
      \node[align=center,text width=3.65cm,anchor=north] at (0,-1.1)
        {Promote $AD$ and $BC$ to $1$ (green).\\
         $y(\delta(S))=1+\frac12+\frac12=2$.};
    \end{scope}
    \draw[transformationarrow] (9.25,1.3)--node[above,font=\scriptsize]{round}(10.55,1.3);
    \draw[transformationarrow] (15.85,1.3)--node[above,font=\scriptsize]{repair}(17.15,1.3);
    \end{tikzpicture}
  }
  \caption{Contracting the integral components and repairing
    the half-integral rounding. The highlighted three-edge
    cut has value $2$ under $x$, but only $3/2$ under
    $\bar x$. Promoting the two green edges to $1$ repairs
    all bad cuts in this example. Basicness is not needed for the contraction and repair illustrated here.}
  \label{fig:contraction-repair}
\end{figure}

\paragraph{Algorithm B: repair a half-integral solution.}
Algorithm B gives the complementary guarantee: its output cost is close to $\nicefrac{5}{3}\ \LP$ when $\gain(x)$ is small. It keeps every variable with value $0$ or $1$ and replaces every positive fractional variable by $\nicefrac{1}{2}$. Call the resulting vector $\bar x$. This operation saves $\Delta^c_{(\nicefrac{1}{2},1)}$ on the above-half edges and adds $\Delta^c_{(0,\nicefrac{1}{2})}$ on the below-half edges. Thus $\bar x$ takes values in $\{0,\nicefrac{1}{2},1\}$, but it may violate some cut constraints. We must determine which cuts can fail and how cheaply they can be repaired. To repair $\bar x$, we select fractional support edges crossing
every bad cut and increase their values to $1$.
These steps are also illustrated in \autoref{fig:contraction-repair}.

Cuts containing integral support edges are safe. Two such edges already contribute $2$. If there is exactly one, feasibility of $x$ forces at least two additional positive fractional edges in the cut; after rounding, these contribute another $1$. 
We may therefore focus on shores crossed by no integral edge. Contracting each connected component of $(V,E_1)$ represents precisely these shores in an auxiliary graph containing only positive fractional edges. 
If there is only one vertex after contraction, no repair is needed. 
Otherwise, every nontrivial cut of this graph contains at least three edges, because fewer edges with values strictly below $1$ cannot carry total LP value $2$.

After rounding, four fractional support edges suffice. Consequently, the only bad cuts have exactly three edges. If such cuts exist, they are global minimum cuts, and their shores form an uncrossable family.
Uncrossability means that, for any two shores in the family, either their intersection and union belong to the family or their two differences also belong to the family. In this setting, the property follows from the submodularity and posimodularity of the cut function: suitable nontrivial new shores have cut size at least three, and the two original cuts have total size six, forcing equality. Repairing $\bar x$ amounts to choosing edges that cross every bad shore and increasing their values from $\nicefrac{1}{2}$ to $1$.

Uncrossability allows us to use the factor-$2$ primal-dual covering algorithm of Williamson et al.~\cite{WGMV1995}. To bound its cost, we construct a fractional cover: a nonnegative vector assigning total weight at least $1$ to the edges crossing each bad shore. On the auxiliary graph, the fractional cover supplied to that algorithm is
\[
 z_e:=\max\{0,2x_e-1\}.
\]
On a three-edge cut $\delta(S)$, feasibility of $x$ gives
\[
 z(\delta(S))\ge2x(\delta(S))-3\ge1.
\]
Only above-half edges have positive $z$-value. The covering algorithm chooses edges of total cost at most $4\Delta^c_{(\nicefrac{1}{2},1)}$ that cross every bad shore. Promoting these edges from $\nicefrac{1}{2}$ to $1$ repairs all bad cuts at half that cost, producing a feasible half-integral vector $y$.

Each selected edge raises the value of every bad cut containing it by $\nicefrac{1}{2}$, so crossing every bad shore suffices to restore feasibility. The bad cuts can be enumerated in polynomial time by testing all triples of auxiliary edges for disconnection.

Starting from the cost of $\bar x$ and adding the repair cost gives the intermediate bound
\[
 c^\top y\le
 \LP+\Delta^c_{(0,\nicefrac{1}{2})}
 +\Delta^c_{(\nicefrac{1}{2},1)}.
\]
The savings on above-half edges pay for part of the repair. It remains to control the below-half deviation in terms of the gain.

Here, the basic-solution property enters: at most $2|V|-1$ edges are fractional, while the cut constraints for singleton shores force $x(E)\ge|V|$. These two facts prevent a large total deficit below $\nicefrac{1}{2}$ unless it is balanced by integral edges or an excess above $\nicefrac{1}{2}$. More precisely,
\[
 \Delta_{(0,\nicefrac{1}{2})}
 \le |E_1|+\Delta_{(\nicefrac{1}{2},1)}.
\]
This inequality is unweighted. The normalization $1\le c_e\le M$ lets us charge each unit of below-half deviation at cost at most $M$, while integral and above-half edges contribute at least their unweighted amounts to the gain. This is why the aspect ratio enters the guarantee. Together with the repair estimate, it yields
\[
 c^\top y\le\LP+M\gain(x).
\]
Azevedo's theorem~\cite{Azevedo2024} assumes a feasible half-integral solution to the LP relaxation and yields an integral solution of cost at most
$\nicefrac{5}{3}$ times that of the fractional solution. More specifically, it rounds $y$ to a subgraph $H_B$ of cost at most $\nicefrac{5}{3} (\LP+M\gain(x))$. Thus, a small gain makes both the repair and the cost increase affordable.

\paragraph{Combining the guarantees.}

Algorithm A pays at most $2\LP-\gain(x)$, whereas Algorithm B pays at most $\nicefrac{5}{3} (\LP+M\gain(x))$. These bounds coincide when $\gain(x)=\LP/(5M+3)$. Above this threshold, Algorithm A gives the desired improvement, and below it, Algorithm B does. Returning the cheaper subgraph therefore gives cost at most $(2-\tfrac{1}{5M+3})\LP$, and hence the same factor relative to $\OPT$. The following sections establish the two guarantees and give the details of each construction.

\section{Algorithm A: preselect the large variables}\label{sec:first-alg}

Algorithm A uses the gain identified above by preselecting every edge whose LP value exceeds $\nicefrac{1}{2}$. It completes this set using Jain's algorithm under modified costs. Let
\[
 E_{(\nicefrac{1}{2},1]}:=E_{(\nicefrac{1}{2},1)} \cup E_1=\{e\in E:x_e>\nicefrac{1}{2}\}.
\]
Define modified nonnegative costs
\[
 c'_e:=
 \begin{cases}
  0,&e\in E_{(\nicefrac{1}{2},1]},\\
  c_e,&e\notin E_{(\nicefrac{1}{2},1]}.
 \end{cases}
\]

We make use of Jain's~\cite{Jain2001} classical 2-approximation for survivable network design:

\begin{theorem}[Jain~{\cite[Theorem 3.4]{Jain2001}}]\label{thm:jain}
For survivable network design with skew-supermodular cut requirements, and in particular for weighted $2$ECSS, there is a polynomial-time factor-$2$ approximation. More precisely, given a nonnegative cost vector $d\in\Q_{\ge0}^E$, one can find a 2-edge-connected spanning subgraph $H$ with
\[
 d(H)\le 2\min\left\{d^\top z:z\in P_{2\mathrm{EC}}(G)\right\}.
\]
\end{theorem}

We will apply \cref{thm:jain} to the modified cost vector $c'$ that assigns cost zero to a preselected set of edges. Jain's theorem allows nonnegative costs, so zero costs cause no difficulty.

Run Jain's factor-$2$ algorithm with respect to $c'$ and let $H'$ be the resulting 2-edge-connected spanning subgraph. We finally return
\[
 H_A:=H'\cup E_{(\nicefrac{1}{2},1]}.
\]
Adding $E_{(\nicefrac{1}{2},1]}$ preserves 2-edge-connectivity, so $H_A$ is feasible.

\begin{lemma}\label{lem:algorithm-A}
The solution $H_A$ satisfies
\[
 c(H_A)\le2\LP-\gain(x).
\]
\end{lemma}

\begin{proof}
The original vector $x$ is feasible for the cut LP with costs $c'$ and satisfies
\[
 (c')^\top x
 =\sum_{e\notin E_{(\nicefrac{1}{2},1]}}c_ex_e.
\]
Therefore, the optimum value of the modified LP is at most this quantity. By \cref{thm:jain},
\[
 c'(H')\le2\sum_{e\notin E_{(\nicefrac{1}{2},1]}}c_ex_e.
\]
Because the edges of $E_{(\nicefrac{1}{2},1]}$ have zero modified cost,
\[
 c(H_A)
 \le c(E_{(\nicefrac{1}{2},1]})+c'(H')
 \le c(E_{(\nicefrac{1}{2},1]})+2\sum_{e\notin E_{(\nicefrac{1}{2},1]}}c_ex_e.
\]
We compare this with $2\LP=2\sum_e c_ex_e$. For $e\in E_1$, the difference between the contribution $2c_ex_e=2c_e$ in $2\LP$ and the contribution $c_e$ in the displayed upper bound is $c_e$. For $e\in E_{(\nicefrac{1}{2},1)}$, the difference is
\[
 2c_ex_e-c_e
 =2c_e\left(x_e-\frac12\right).
\]
All other edges have identical contribution in the two expressions. Consequently,
\[
 2\LP-c(H_A)
 \ge c(E_1)+2\Delta^c_{(\nicefrac{1}{2},1)}
 =\gain(x),
\]
which proves the claim.
\end{proof}

\section{Algorithm B: repair and round a half-integral solution}\label{sec:repair}

Algorithm B first replaces the positive fractional variables of $x$ by $\nicefrac{1}{2}$, then repairs any violated cuts by promoting selected edges to value $1$. This produces a feasible half-integral vector $y$. It then applies Azevedo's rounding theorem~\cite{Azevedo2024} to $y$ and returns a minimum-cost subgraph $H_B$ among the six subgraphs produced by that theorem. We establish feasibility and the cost bound for $y$ before stating the rounding theorem and deriving the guarantee for $H_B$.

\subsection{The naive half-integral vector and its bad cuts}

Start by setting every positive fractional variable to $\nicefrac{1}{2}$:
\[
 \bar x_e:=
 \begin{cases}
  1,&x_e = 1,\\
  \nicefrac{1}{2},&0<x_e<1,\\
  0,&x_e=0.
 \end{cases}
\]

For $e\in E_{(\nicefrac{1}{2},1)}$, replacing $x_e$ with $\nicefrac{1}{2}$ decreases cost by $c_e(x_e-\nicefrac{1}{2})$; summing gives $\Delta^c_{(\nicefrac{1}{2},1)}$. For $e\in E_{(0,\nicefrac{1}{2})}$, it increases cost by $c_e(\nicefrac{1}{2}-x_e)$; summing gives $\Delta^c_{(0,\nicefrac{1}{2})}$. Thus
\begin{equation}\label{eq:xbar-cost}
 c^\top\bar x=\LP-\Delta^c_{(\nicefrac{1}{2},1)}+\Delta^c_{(0,\nicefrac{1}{2})}.
\end{equation}
The vector $\bar x$ need not be feasible. We now characterize all cuts that can violate a $2$ECSS constraint.

First, consider a cut $\delta_G(S)$ containing an edge of $E_1$. If it contains at least two such edges, its value under $\bar x$ is at least $2$. If exactly one integral edge crosses $S$, feasibility of $x$ forces at least two positive fractional edges to cross $S$ as well; hence, $\bar x$ gives the cut $\delta_G(S)$ value at least $1+\nicefrac12+\nicefrac12=2$. Consequently, every cut containing an edge of $E_1$ is satisfied.
If $(V,E_1)$ is connected, every nontrivial cut contains such
an edge, so $\bar x$ is feasible. In that case, set
$E_{\mathrm{repair}}:=\emptyset$ and $y:=\bar x$;
no repair is needed.

It therefore remains to consider the positive fractional edges: contract every connected component of $G_1 = (V, E_1)$, keep the positive fractional edges between distinct contracted components, and delete loops. Denote the resulting multigraph by $G_{\mathrm{frac}}$. The connected components of $(V,E_1)$ are found in linear time. Contracting them and deleting loops gives $G_{\mathrm{frac}}$ in polynomial time. We identify every non-loop edge of $G_{\mathrm{frac}}$ with its corresponding original edge of $G$ and retain its $x$-value and cost. Every nontrivial cut of $G_{\mathrm{frac}}$ corresponds exactly to a cut of $G$ containing no edge of $E_1$. If no such cut exists, no repair is needed, as discussed above. Hence, for the remainder of the repair construction, assume that $|V(G_{\mathrm{frac}})|\ge2$.

\begin{lemma}\label{lem:Gfrac-three-connected}
If $G_{\mathrm{frac}}$ has at least two vertices, every nontrivial cut of $G_{\mathrm{frac}}$ contains at least three edges. In particular, the edge connectivity of $G_{\mathrm{frac}}$ is at least $3$.
\end{lemma}

\begin{proof}
Let $S$ be a nonempty proper shore of $G_{\mathrm{frac}}$ and identify it with the shore formed by the union of the corresponding $E_1$-components in $G$. No edge of $E_1$ crosses $S$. Hence, every positive edge crossing $S$ is fractional and has $x_e<1$. Feasibility of $x$ gives
\[
 x(\delta_{G_{\mathrm{frac}}}(S))=x(\delta_G(S))\ge2.
\]
One or two positive fractional edges cannot have total $x$-value at least $2$, because each has value strictly smaller than $1$. Thus $|\delta_{G_{\mathrm{frac}}}(S)|\ge3$.
\end{proof}

\begin{lemma}[Characterization of bad cuts]\label{lem:bad-cuts}
A nonempty proper shore $S$ of $G$ satisfies $\bar x(\delta_G(S))<2$ if and only if no edge of $E_1$ crosses $S$ and exactly three positive fractional edges cross $S$. Equivalently, after contraction, the violated cuts are exactly the three-edge cuts of $G_{\mathrm{frac}}$.
\end{lemma}

\begin{proof}
By the preceding argument, a violated cut contains no edge of $E_1$ and therefore corresponds to a cut of $G_{\mathrm{frac}}$.
By \cref{lem:Gfrac-three-connected} it contains at least three support edges. If it contains at least four, then
\[
 \bar x(\delta(S))\ge4\cdot\frac12=2.
\]
Thus, a violation is possible only for a cut containing exactly three fractional support edges. Conversely, every three-edge cut of $G_{\mathrm{frac}}$ corresponds to a cut of $G$ containing no edge of $E_1$ and has $\bar x$-value exactly $3/2$. Hence, the violated cuts of $\bar x$ are exactly the cuts corresponding to three-edge cuts of $G_{\mathrm{frac}}$.
\end{proof}

Let
\[
 \mathcal C_3:=\{\emptyset \neq S\subsetneq V(G_{\mathrm{frac}}): |\delta_{G_{\mathrm{frac}}}(S)|=3\}.
\]
If $\mathcal C_3\neq\emptyset$, then by \cref{lem:Gfrac-three-connected} the global edge connectivity of $G_{\mathrm{frac}}$ is exactly $3$, and $\mathcal C_3$ is the family of shores of global minimum cuts.

\subsection{Shores of three-edge global minimum cuts form an uncrossable family}

We include the standard proof because it is short, and this property is essential for the repair algorithm.

\begin{definition}[Submodularity, posimodularity]
A set function $f: 2^V \to \R$ is \emph{submodular} if
\[
f(A)+f(B)\geq f(A\cap B)+f(A\cup B)
\]
for all \(A,B\subseteq V\), and \emph{posimodular} if
\[
f(A)+f(B)\geq f(A\setminus B)+f(B\setminus A)
\]
for all \(A,B \subseteq V\).
\end{definition}
For an undirected graph $G$, the cut function $|\delta_G(\cdot)|$ is symmetric, submodular, and posimodular \cite{ChekuriJain2025}.
\begin{definition}[Uncrossable family]
A family $\mathcal F\subseteq 2^V$ of shores is \emph{uncrossable} if, for every $A,B\in\mathcal F$, either
\[
 A\cap B,\ A\cup B\in\mathcal F,
\]
or
\[
 A\setminus B,\ B\setminus A\in\mathcal F.
\]
Trivial shores $\emptyset,V$ are not included in the families considered below.
\end{definition}

\begin{lemma}\label{lem:mincuts-uncrossable}
The family $\mathcal C_3$ of three-edge global minimum-cut shores of $G_{\mathrm{frac}}$ is uncrossable.
\end{lemma}

\begin{proof}
If $\mathcal C_3=\emptyset$, there is nothing to prove. Otherwise, the global minimum cut value of $G_{\mathrm{frac}}$ is $3$. Let $A,B\in\mathcal C_3$, so
\[
 |\delta_{G_{\mathrm{frac}}}(A)|=|\delta_{G_{\mathrm{frac}}}(B)|=3.
\]
If both $A\cap B$ and $A\cup B$ are nontrivial, then by submodularity,
\[
 6=|\delta_{G_{\mathrm{frac}}}(A)|+|\delta_{G_{\mathrm{frac}}}(B)|
 \geq |\delta_{G_{\mathrm{frac}}}(A\cap B)| + |\delta_{G_{\mathrm{frac}}}(A\cup B)|
 \geq 3 + 3 = 6.
\]
Thus, equality holds throughout, and $A\cap B,A\cup B\in\mathcal C_3$.

It remains to consider the cases in which one of $A\cap B$ and $A\cup B$ is trivial. If $A\subseteq B$ or $B\subseteq A$, then the first uncrossing alternative already consists of $A$ and $B$ (up to repetition), so it holds. Otherwise, $A\setminus B$ and $B\setminus A$ are both nonempty. They are also proper. By posimodularity,
\[
 6= |\delta_{G_{\mathrm{frac}}}(A)| + |\delta_{G_{\mathrm{frac}}}(B)|
 \geq |\delta_{G_{\mathrm{frac}}}(A\setminus B)| + |\delta_{G_{\mathrm{frac}}}(B\setminus A)|
 \geq 3 + 3 = 6.
\]
Hence, both differences are global minimum-cut shores and belong to $\mathcal C_3$. This is precisely the second uncrossing alternative.
\end{proof}

\subsection{The deviations above one half fractionally cover every bad cut}

Define
\[
 z_e:=\max\{0,2x_e-1\}
\]
for every fractional edge of $G_{\mathrm{frac}}$. Thus $z_e>0$ only when $e\in E_{(\nicefrac{1}{2},1)}$.

We will use the following theorem to turn the fractional cover $z$ into a set of repair edges at most twice as costly.
\begin{theorem}[Williamson--Goemans--Mihail--Vazirani~{\cite[Lemma 2.1]{WGMV1995}}]\label{thm:wgmv}
Let $\mathcal F$ be an uncrossable family of nonempty proper shores of a graph on vertex set $W$, let $L$ be a set of candidate undirected edges on $W$, and let $d\in\Q_{\ge0}^L$. Consider the edge-cover LP
\[
 \min\left\{d^\top u:
 u(L\cap\delta(S))\ge1\ \forall S\in\mathcal F,\ u\ge0\right\},
\]
and assume it is feasible. Given a polynomial-time enumerator of $\mathcal{F}$, there is a polynomial-time primal-dual algorithm returning $J\subseteq L$ that crosses every shore in $\mathcal F$ and satisfies
\[
 d(J)\le2\,d^\top u
\]
for every feasible fractional cover $u$.
\end{theorem}

The formulation in \cref{thm:wgmv} is the standard \enquote{covering an uncrossable set family by edges} consequence of the primal-dual framework in~\cite{WGMV1995}; see also Nutov~\cite{Nutov2023}, which explicitly states this formulation and its factor-$2$ guarantee.

\begin{lemma}\label{lem:z-cover}
The vector $z$ is a feasible fractional edge cover of $\mathcal C_3$: for every $S\in\mathcal C_3$,
\[
 z(\delta_{G_{\mathrm{frac}}}(S))\ge1.
\]
Moreover,
\[
 c^\top z\le2\Delta^c_{(\nicefrac{1}{2},1)}.
\]
\end{lemma}

\begin{proof}
Fix a shore $S\in\mathcal C_3$. Exactly three positive fractional edges cross $S$. Therefore
\begin{align*}
 z(\delta_{G_{\mathrm{frac}}}(S))
 &=\sum_{e\in\delta_{G_{\mathrm{frac}}}(S)}\max\{0,2x_e-1\}\\
 &\ge\sum_{e\in\delta_{G_{\mathrm{frac}}}(S)}(2x_e-1)\\
 &=2x(\delta_{G_{\mathrm{frac}}}(S))-3\\
 &\ge1,
\end{align*}
where the last inequality follows from feasibility of $x$.

For the cost bound, only edges in $E_{(\nicefrac{1}{2},1)}$ have positive $z$-value, and for such an edge
\[
 z_e=2\left(x_e-\frac12\right).
\]
Thus the total $z$-cost of non-loop edges in $G_{\mathrm{frac}}$ is at most
\[
 2\sum_{e\in E_{(\nicefrac{1}{2},1)}}c_e\left(x_e-\frac12\right)=2\Delta^c_{(\nicefrac{1}{2},1)}.
\]
\end{proof}

We can enumerate $\mathcal C_3$ in polynomial time by testing every triple of edges of $G_{\mathrm{frac}}$ for disconnection. Since the graph is 3-edge-connected, each disconnecting triple is a cut and leaves exactly two components, yielding its two shores.

Set $L:=E_{(\nicefrac{1}{2},1)}\cap E(G_{\mathrm{frac}})$. The vector $z$ is zero outside $L$, so its restriction to $L$ remains a feasible fractional cover with the same cost. Applying \cref{thm:wgmv} with candidate set $L$ therefore gives a repair set consisting only of above-half edges.

\begin{corollary}\label{cor:repair-set}
There is a polynomial-time algorithm that finds a set $E_{\mathrm{repair}}\subseteq E_{(\nicefrac{1}{2},1)}\cap E(G_{\mathrm{frac}})$ crossing every shore in $\mathcal C_3$ and satisfying
\[
 c(E_{\mathrm{repair}})\le4\Delta^c_{(\nicefrac{1}{2},1)}.
\]
\end{corollary}

\begin{proof}
By \cref{thm:wgmv,lem:z-cover},
\[
 c(E_{\mathrm{repair}})\le2c^\top z\le4\Delta^c_{(\nicefrac{1}{2},1)}.
\]
\end{proof}

\subsection{The repaired half-integral vector}

Define $y\in\{0,\nicefrac{1}{2},1\}^E$ by
\begin{equation}\label{eq:y-def}
 y_e:=
 \begin{cases}
  1,&e\in E_1\cup E_{\mathrm{repair}},\\
  \nicefrac{1}{2},&e \in E_{(0, 1)} \setminus E_{\mathrm{repair}},\\
  0,&x_e=0.
 \end{cases}
\end{equation}

\begin{lemma}\label{lem:y-feasible}
The vector $y$ belongs to $P_{2\mathrm{EC}}(G)$.
\end{lemma}

\begin{proof}
Let $S$ be a nonempty proper shore of $G$.

If at least two edges of $E_1$ cross $S$, then immediately
\[
 y(\delta(S))\ge2.
\]
Suppose exactly one edge of $E_1$ crosses $S$. As in the proof of \cref{lem:bad-cuts}, feasibility of $x$ implies that at least two positive fractional edges also cross $S$. Hence
\[
 y(\delta(S))\ge1+\frac12+\frac12=2.
\]

Finally, suppose no edge of $E_1$ crosses $S$. Then $S$ is a union of connected components of $(V,E_1)$ and corresponds to a shore of $G_{\mathrm{frac}}$. By \cref{lem:Gfrac-three-connected}, at least three positive fractional support edges cross. If at least four cross, then
\[
 y(\delta(S))\ge4\cdot\frac12=2.
\]
If exactly three cross, then the corresponding shore belongs to $\mathcal C_3$. By construction, $E_{\mathrm{repair}}$ crosses every shore in $\mathcal C_3$, so one of these three edges has $y$-value $1$ and the other two have value at least $\nicefrac{1}{2}$. Therefore
\[
 y(\delta(S))\ge1+\frac12+\frac12=2.
\]
Thus, every cut constraint is satisfied.
\end{proof}

\begin{lemma}\label{lem:y-cost-first}
The repaired vector satisfies
\[
 c^\top y\le \LP+\Delta^c_{(0,\nicefrac{1}{2})}+\Delta^c_{(\nicefrac{1}{2},1)}.
\]
\end{lemma}

\begin{proof}
By \eqref{eq:xbar-cost}, rounding all positive fractional variables to $\nicefrac{1}{2}$ gives cost
\[
 c^\top\bar x=\LP-\Delta^c_{(\nicefrac{1}{2},1)}+\Delta^c_{(0,\nicefrac{1}{2})}.
\]
The vector $y$ is obtained from $\bar x$ by promoting every edge in $E_{\mathrm{repair}}\subseteq E_{(\nicefrac{1}{2},1)}$ from $\nicefrac{1}{2}$ to $1$. This increases the cost by $c(E_{\mathrm{repair}})/2$. By \cref{cor:repair-set},
\[
 \frac12c(E_{\mathrm{repair}})\le2\Delta^c_{(\nicefrac{1}{2},1)}.
\]
Consequently,
\[
 c^\top y
 \le \LP-\Delta^c_{(\nicefrac{1}{2},1)}+\Delta^c_{(0,\nicefrac{1}{2})}+2\Delta^c_{(\nicefrac{1}{2},1)}
 =\LP+\Delta^c_{(0,\nicefrac{1}{2})}+\Delta^c_{(\nicefrac{1}{2},1)}.
\]
\end{proof}

\subsection{Bounded aspect ratio controls the downward deviation}\label{sec:bounded}

The only remaining term in \cref{lem:y-cost-first} that is not directly controlled by $\gain(x)$ is $\Delta^c_{(0,\nicefrac{1}{2})}$. This is where both the sparsity of basic feasible solutions and the bounded positive cost aspect ratio enter.

We use the following standard laminar-basis bound. It bounds the number of fractional edges in a basic feasible solution and is the only basic-solution property needed in the reduction. Its proof is given in \cref{sec:sparsity}.

\begin{restatable}[Standard laminar-basis bound {\cite[Lemma~4.3]{Jain2001}}, {\cite[Section~2]{GGTW2009}}, { \cite[Theorem~14]{Azevedo2024}}]{lemma}{sparsitybound}\label{thm:sparsity}
If $x$ is a basic feasible solution of $P_{2\mathrm{EC}}(G)$, then the number of fractional edges satisfies
\[
 |E_{(0, 1)}|\le2|V|-1.
\]
\end{restatable}

\begin{lemma}\label{lem:deviation-count}
For a basic feasible solution $x$,
\[
 \Delta_{(0,\nicefrac{1}{2})}\le |E_1|+\Delta_{(\nicefrac{1}{2},1)}.
\]
\end{lemma}

\begin{proof}
By the definitions of the edge classes and deviations,
\begin{equation}\label{eq:xE-decomp}
 x(E)=|E_1|+\frac12|E_{(0,1)}|+\Delta_{(\nicefrac{1}{2},1)}-\Delta_{(0,\nicefrac{1}{2})}.
\end{equation}
On the other hand, the cut constraints for singleton shores give $x(\delta(v)) \geq 2$ for all $v \in V$. Summing over all vertices counts each edge twice, so
\[
 2x(E)=\sum_{v\in V}x(\delta(v))\ge2n.
\]
Dividing by two gives
\begin{equation}\label{eq:xE-n}
 x(E)\ge n.
\end{equation}
By \cref{thm:sparsity}, $|E_{(0,1)}| \leq 2n-1 \leq 2n$. Combining \eqref{eq:xE-decomp} and \eqref{eq:xE-n},
\begin{align*}
 n
 &\le |E_1|+\frac12|E_{(0,1)}|+\Delta_{(\nicefrac{1}{2},1)}-\Delta_{(0,\nicefrac{1}{2})}\\
 &\le |E_1|+n+\Delta_{(\nicefrac{1}{2},1)}-\Delta_{(0,\nicefrac{1}{2})}.
\end{align*}
Rearranging gives
\[
 \Delta_{(0,\nicefrac{1}{2})}\le |E_1|+\Delta_{(\nicefrac{1}{2},1)}.
\]
\end{proof}

Notice that the basic-solution property enters this argument only through the sparsity bound $|E_{(0,1)}|\le2n-1$ from \cref{thm:sparsity}; all other ingredients apply to an arbitrary feasible vector.

We now use the standing cost normalization \eqref{eq:bounded-costs} to turn the unweighted deviation bound into a cost bound.

\begin{lemma}\label{lem:bounded-cost-control} The sum of the fractional deviations is bounded by
\[
 \Delta^c_{(0,\nicefrac{1}{2})}+\Delta^c_{(\nicefrac{1}{2},1)}\le M\gain(x).
\]
Consequently, the half-integral vector $y$ constructed in \eqref{eq:y-def} satisfies
\[
 c^\top y\le \LP+M\gain(x).
\]
\end{lemma}

\begin{proof}
Because $c_e\le M$ for every edge,
\[
 \Delta^c_{(0,\nicefrac{1}{2})}
 =\sum_{e\in E_{(0,\nicefrac{1}{2})}}c_e\left(\frac12-x_e\right)
 \le M\Delta_{(0,\nicefrac{1}{2})}.
\]
By \cref{lem:deviation-count}, \[\Delta^c_{(0,\nicefrac{1}{2})}\le M\bigl(|E_1|+\Delta_{(\nicefrac{1}{2},1)}\bigr).\] The lower cost bound $c_e\ge1$ implies $|E_1|\le c(E_1)$ and $\Delta_{(\nicefrac{1}{2},1)} \leq \Delta^c_{(\nicefrac{1}{2},1)}$. Hence,
\[
 \Delta^c_{(0,\nicefrac{1}{2})}\le M\bigl(c(E_1)+\Delta^c_{(\nicefrac{1}{2},1)}\bigr).
\]
Therefore, since $M\ge1$ and hence $M+1\le2M$,
\begin{align*}
 \Delta^c_{(0,\nicefrac{1}{2})}+\Delta^c_{(\nicefrac{1}{2},1)}
 &\le M c(E_1)+(M+1)\Delta^c_{(\nicefrac{1}{2},1)}\\
 &\le M c(E_1)+2M \Delta^c_{(\nicefrac{1}{2},1)}\\
 &=M\bigl(c(E_1)+2\Delta^c_{(\nicefrac{1}{2},1)}\bigr)\\
 &=M\gain(x).
\end{align*}
Finally, \cref{lem:y-cost-first} gives
\[
 c^\top y\le \LP+\Delta^c_{(0,\nicefrac{1}{2})}+\Delta^c_{(\nicefrac{1}{2},1)}\le \LP+M\gain(x).
\]
\end{proof}

\subsection{Completing Algorithm B by half-integral rounding}\label{sec:rounding}

The repair and cost analysis give a feasible half-integral vector $y \in P_{2\mathrm{EC}}(G)$ with $c^\top y\le\LP+M\gain(x)$. To complete Algorithm B, we now round $y$ to a 2-edge-connected spanning subgraph. We state the imported rounding theorem due to Azevedo~\cite{Azevedo2024} before applying it; its proof is in \cref{sec:half-integral}.

\begin{restatable}[Azevedo~{\cite[Theorem~20 and Corollary~21]{Azevedo2024}}]{theorem}{azevedorounding}\label{thm:azevedo}
Let $G=(V,E)$ be an undirected graph and let $y\in P_{2\mathrm{EC}}(G)$ be half-integral. There is a polynomial-time algorithm that finds six 2-edge-connected spanning subgraphs $H_1,\ldots,H_6$ satisfying
\[
 \frac16\sum_{i=1}^6\chi^{H_i}
 \le \frac53 y
\]
coordinatewise.
Consequently, for every cost vector $d\in\Q_{\ge0}^E$, one can find in polynomial time a 2-edge-connected spanning subgraph $H$ such that
\[
 d(H)\le\frac53 d^\top y.
\]
\end{restatable}

Algorithm B applies \cref{thm:azevedo} to the repaired vector $y$ with cost vector $c$ and returns a subgraph $H_B$ of minimum cost among $H_1,\ldots,H_6$. The repair construction and the rounding theorem both run in polynomial time.

\begin{lemma}\label{lem:algorithm-B}
Algorithm B returns a 2-edge-connected spanning subgraph $H_B$ in polynomial time, with
\[
 c(H_B)\le\frac53\bigl(\LP+M\gain(x)\bigr).
\]
\end{lemma}

\begin{proof}
By \cref{lem:y-feasible}, $y\in P_{2\mathrm{EC}}(G)$, and by construction, $y$ is half-integral. By \cref{lem:bounded-cost-control},
\[
 c^\top y\le \LP+M\gain(x).
\]
By \cref{thm:azevedo}, the minimum-cost subgraph $H_B$ selected by Algorithm B satisfies
\[
 c(H_B)\le\frac53c^\top y
 \le\frac53(\LP+M\gain(x)).
\]
\end{proof}

\section{Balancing the two algorithms}\label{sec:main-proof}

Algorithms A and B are now fully specified. Their guarantees in \cref{lem:algorithm-A,lem:algorithm-B} depend on the same parameter $\gain(x)$: Algorithm A improves as this gain increases, while Algorithm B gives the stronger bound when the gain is small. Returning the cheaper of $H_A$ and $H_B$ yields the following approximation ratio.

\main*

\begin{proof}
Run both algorithms and return the cheaper of $H_A$ and $H_B$. By \cref{lem:algorithm-A,lem:algorithm-B},
\begin{align*}
 c(H_A)&\le2\LP-\gain(x),\\
 c(H_B)&\le\frac53(\LP+M\gain(x)).
\end{align*}
We distinguish two cases according to the value of $\gain(x)$. If
\[
 \gain(x)\ge \frac{\LP}{5M+3},
\]
then Algorithm A gives
\[
 c(H_A)\le 2\LP-\gain(x)
 \le \left(2-\frac{1}{5M+3}\right)\LP.
\]

Otherwise,
\[
 \gain(x)<\frac{\LP}{5M+3},
\]
and Algorithm B gives
\begin{align*}
 c(H_B)
 &\le \frac53\bigl(\LP+M\gain(x)\bigr)\\
 &< \frac53\left(1+\frac{M}{5M+3}\right)\LP\\
 &= \left(2-\frac{1}{5M+3}\right)\LP.
\end{align*}
Thus, the cheaper of $H_A$ and $H_B$ satisfies
\[
 c(H)\le
 \left(2-\frac{1}{5M+3}\right)\LP
 \le
 \left(2-\frac{1}{5M+3}\right)\OPT,
\]
where the second inequality uses the LP lower bound
$\LP\le\OPT$.
\end{proof}

\begin{remark}
The algorithm is polynomial for arbitrary rational positive costs; no step requires $M$ to be a fixed constant. What becomes constant only under bounded aspect ratio is the amount by which the approximation factor is separated from $2$.
\end{remark}

\section{Conclusion}

Combining Algorithms A and B with Azevedo's $\nicefrac{5}{3}$ half-integral rounding theorem~\cite{Azevedo2024} gives a polynomial-time approximation ratio of
\[
 2-\frac{1}{5M+3}
\]
for weighted $2$ECSS with positive rational edge costs of aspect ratio at most $M$. Thus, every fixed bound on the cost aspect ratio yields a constant approximation factor strictly below $2$.

Our algorithms use two main structural ingredients. First, the sparsity of a basic feasible LP solution, together with the cut constraints for singleton shores, controls the unweighted deviation below $\nicefrac{1}{2}$. The bounded positive cost aspect ratio converts this into a cost bound. Second, after contracting the integral support, rounding fractional variables to $\nicefrac{1}{2}$ can violate only three-edge global minimum cuts. The shores of these cuts form an uncrossable family, permitting a low-cost repair. Algorithm A exploits a large value of $\gain(x)$ directly, while Algorithm B uses the repaired half-integral vector to obtain its guarantee when $\gain(x)$ is small.

The main open question is whether weighted $2$ECSS admits an approximation factor $2-\varepsilon$ for a constant $\varepsilon>0$ independent of the cost aspect ratio. Our guarantee approaches $2$ as $M$ grows, so it does not resolve this question.

\paragraph{Use of generative AI.}
The main ideas were developed with the assistance of GPT-6.1 Sol and GPT-6.2 Astra (OpenAI). 
The AI agents assisted in writing the proofs, preparing the figure, and improving the language and presentation.
All proofs and the text of this paper were verified and revised by the authors, who take full
responsibility for its content.

\appendix

\section{Proof of the sparsity bound}\label{sec:sparsity}

The following result is a standard laminar-basis bound that follows, for instance, from Jain's analysis of laminar families~\cite{Jain2001}, is explicitly noted by Gabow et al.~\cite{GGTW2009}, and again restated as Theorem~14 in Azevedo's thesis \cite{Azevedo2024}. For completeness, we include a proof.

\sparsitybound*

\begin{proof}
 Call a nonempty proper shore $S$ \emph{tight} if $x(\delta(S))=2$. Let $a_S\in\{0,1\}^{E_{(0,1)}}$ be the incidence vector of $\delta(S)$ restricted to $E_{(0,1)}$. We first show that the tight vectors have rank $|E_{(0,1)}|$, then find a laminar family with the same rank, and finally bound its size.

\paragraph{Full rank on the fractional edges.}
Suppose the tight vectors had rank less than $|E_{(0,1)}|$. There would then be a nonzero vector $d\in\R^{E_{(0,1)}}$ with $a_S^\top d=0$ for every tight shore $S$. Extend $d$ by zero on $E\setminus E_{(0,1)} = \{e \in E: x_e \in \{0, 1\}\}$. For sufficiently small $\varepsilon>0$, both $x+\varepsilon d$ and $x-\varepsilon d$ would be feasible: tight cuts keep their values, all other cuts have positive slack, and every variable that moves lies strictly between its bounds. There are only finitely many constraints, so a common positive $\varepsilon$ exists. Moreover, $d$ is orthogonal to every active constraint, including the bound constraints on $E\setminus E_{(0,1)}$. This contradicts the full column rank of the active constraints at a basic feasible solution. Hence, the tight vectors have rank $|E_{(0,1)}|$.

\paragraph{Uncrossing a pair of tight shores.}
Fix a root vertex $r$ and represent every cut by its shore avoiding $r$; complementary shores define the same cut. Let $A,B$ be crossing tight shores, and put $I:=A\cap B$ and $U:=A\cup B$. Both are nonempty proper shores, since $I\neq\emptyset$ and $r\notin U$. For disjoint vertex sets $P,Q$, write $E(P,Q)$ for the edges joining them. The cut-vector identity gives
\[
 4=x(\delta(A))+x(\delta(B))
  =x(\delta(I))+x(\delta(U))
   +2x\bigl(E(A\setminus B,B\setminus A)\bigr).
\]
The correction term counts edges from $A\setminus B$ to $B\setminus A$: each belongs to both original cuts and neither new cut. Every other edge contributes equally to the two cut sums. Feasibility gives $x(\delta(I)),x(\delta(U))\ge2$, so both cuts are tight and the correction term is zero. Since $x\ge0$, every edge in that term has value zero and therefore lies outside $E_{(0,1)}$. Restricting the cut-vector identity to $E_{(0,1)}$ yields
\begin{equation}\label{eq:sparsity-uncrossing}
 a_A+a_B=a_I+a_U.
\end{equation}

\paragraph{A laminar family of full rank.}
Choose an inclusion-maximal laminar family $\mathcal L$ of tight shores whose vectors are linearly independent, and let $W:=\operatorname{span}\{a_S:S\in\mathcal L\}$. We claim that every tight vector lies in $W$.

Otherwise, choose a tight shore $A$ with $a_A\notin W$ that crosses as few members of $\mathcal L$ as possible. It must cross some $B\in\mathcal L$: if it crossed none, adding $A$ would preserve laminarity and linear independence, contradicting maximality. By \eqref{eq:sparsity-uncrossing},
\[
 a_A=a_{A\cap B}+a_{A\cup B}-a_B.
\]
Since $a_B\in W$ and $a_A\notin W$, at least one of $a_{A\cap B}$ and $a_{A\cup B}$ lies outside $W$.

Both new shores cross fewer members of $\mathcal L$ than $A$ does. They are nested with $B$, so the crossing with $B$ disappears. To see that no new crossing appears, take any $C\in\mathcal L$ that does not cross $A$. Apart from $C=B$, laminarity leaves three cases:
\begin{itemize}
 \item If $C\subsetneq B$, then $C\subseteq A\cup B$. Since $A$ extends outside $B$, it cannot be contained in $C$; thus $C$ is either contained in $A$ or disjoint from $A$. Accordingly, $C$ is contained in or disjoint from $A\cap B$.
 \item If $B\subsetneq C$, then $A\cap B\subseteq C$. Since $A$ meets $B$, it meets $C$; hence $A$ and $C$ are nested, and so are $A\cup B$ and $C$.
 \item If $C\cap B=\emptyset$, then $C$ is disjoint from $A\cap B$. Since $A$ meets $B$, it cannot be contained in $C$; thus $C$ is contained in $A$ or disjoint from $A$, and consequently contained in or disjoint from $A\cup B$.
\end{itemize}
Choosing a new shore whose vector lies outside $W$ therefore contradicts the minimal number of crossings of $A$. This proves the claim. The vectors of $\mathcal L$ are independent and span all tight vectors, so $|\mathcal L|=|E_{(0,1)}|$. Thus, \eqref{eq:sparsity-uncrossing} is used to preserve the full rank through the minimal-crossings argument; equality of the two sums alone would not justify replacing both vectors in an arbitrary basis.

\paragraph{Counting the laminar shores.}
A laminar family of nonempty shores on an $n$-vertex set has at most $2n-1$ members. Indeed, add the whole ground set and all singletons, preserving laminarity, and form the inclusion tree. Its $n$ leaves are the singletons. Every internal node has at least two children, since its maximal proper members cover it. Such a tree has at most $n-1$ internal nodes, giving at most $2n-1$ nodes in total. Applying this count to $\mathcal L$ yields
\[
 |E_{(0,1)}|=|\mathcal L|\le2|V|-1.
\]
\end{proof}

\section{Proofs for half-integral rounding}\label{sec:half-integral}

The results and proofs in this section follow Section 3.2 of Azevedo’s thesis~\cite{Azevedo2024}, with attribution to earlier work where appropriate. We have adapted the presentation to make the deductions from the Cheriyan--Jord\'an--Ravi coloring~\cite{CheriyanJordanRavi1999} and the Tutte--Nash-Williams spanning-tree packing theorem~\cite{Tutte1961,NashWilliams1961} explicit, while retaining the underlying arguments. We reproduce these proofs for completeness and to make the paper self-contained.

For a half-integral vector $y\in P_{2\mathrm{EC}}(G)$, we use analogous notation to group the edges by value:
\[
 E_{\nicefrac{1}{2}}(y):=\{e\in E:y_e=\nicefrac{1}{2}\},
 \qquad
 E_1(y):=\{e\in E:y_e=1\}.
\]
Edges outside $E_{\nicefrac{1}{2}}(y)\cup E_1(y)$ have $y_e=0$ and will never be used in the rounding below.

The connected-integral-support case uses the following consequence of Cheriyan, Jord\'an, and Ravi's good-coloring theorem~\cite{CheriyanJordanRavi1999}. It is the special case of $k=2$ of the good $(2k-1)$-coloring in their Proposition~1, extended to arbitrary $k$-covers as in the proof of their Theorem~1.

\begin{restatable}[Cheriyan--Jord\'an--Ravi~{\cite[Proposition 1 (i)]{CheriyanJordanRavi1999}}]{theorem}{cjrcoloring}\label{thm:cjr-coloring}
Let $\mathcal L$ be a laminar family of nonempty proper shores of a graph on a finite vertex set, and let $Z$ be an edge set such that
\[
 |Z\cap\delta(S)|\ge2
\]
for all $S\in\mathcal L$. Then, in polynomial time, the edges of $Z$ can be partitioned into three color classes $C_1,C_2,C_3$ so that every shore $S\in\mathcal L$ is crossed by edges of at least two distinct colors. Equivalently, for every $i\in\{1,2,3\}$, the set $Z\setminus C_i$ crosses every shore in $\mathcal L$.
\end{restatable}

\begin{proof}
Proposition 1 (i) from \cite{CheriyanJordanRavi1999} requires $Z$ to be an \emph{inclusion-minimal} 2-cover. To obtain the stated version, first reduce $Z$ to an
inclusion-minimal 2-cover.
  
  Delete edges from $Z$ while preserving at least two crossing edges for each shore $S \in \mathcal{L}$. Apply the proposition with $k = 2$ to the remaining edges. It gives $2k - 1 = 3$ colors and at least two colors crossing each $S$. Then give every deleted edge any of the three colors. Adding those edges back preserves the two colors already crossing each shore, so deleting any one color class still leaves a crossing edge. The deletion checks and CJR’s coloring construction both run in polynomial time.
\end{proof}

Azevedo's connected-integral-support result~\cite{Azevedo2024} follows by applying \cref{thm:cjr-coloring} to the laminar family of shores induced by the bridges of the integral support.

\begin{restatable}[Azevedo~{\cite[Theorem~26]{Azevedo2024}}, adapted from Cheriyan--Jord\'an--Ravi~\cite{CheriyanJordanRavi1999}]{lemma}{connectedhalf}\label{lem:connected-half}
Let $y\in P_{2\mathrm{EC}}(G)$ be half-integral, and suppose the spanning subgraph $(V,E_1(y))$ is connected. Then one can find in polynomial time three 2-edge-connected spanning subgraphs $H_1,H_2,H_3$ such that, coordinatewise,
\[
 \frac13\sum_{i=1}^3\chi^{H_i}_e
 \le
 \begin{cases}
  1,&y_e = 1,\\
  \nicefrac{2}{3},&y_e = \nicefrac{1}{2},\\
  0,&y_e=0.
 \end{cases}
\]
In particular,
\[
 \frac13\sum_{i=1}^3\chi^{H_i}
 \le \frac43 y.
\]
\end{restatable}

\begin{proof}
Let $G_1(y):=(V,E_1(y))$, which is connected by assumption. Contract every maximal 2-edge-connected component of $G_1(y)$. Since the only edges remaining between distinct contracted components are bridges of $G_1(y)$, the resulting bridge-block graph is a tree. Root this tree arbitrarily. For every bridge $b$ of $G_1(y)$, let the shore $S_b\subsetneq V$ be the union of the original vertices in the subtree below $b$. The family
\[
 \mathcal L:=\{S_b:b\text{ is a bridge of }G_1(y)\}
\]
is laminar, and every $S_b\in\mathcal L$ satisfies
\[
 |E_1(y)\cap\delta(S_b)|=1.
\]

Since $y\in P_{2\mathrm{EC}}(G)$ and every positive fractional variable has value $\nicefrac{1}{2}$,
\[
 2\le y(\delta(S_b))
 =1+\frac12|E_{\nicefrac{1}{2}}(y)\cap\delta(S_b)|.
\]
Hence,
\[
 |E_{\nicefrac{1}{2}}(y)\cap\delta(S_b)|\ge2
\]
for all $S_b\in\mathcal L$, so $E_{\nicefrac{1}{2}}(y)$ is a 2-cover of the laminar family $\mathcal L$.

Apply \cref{thm:cjr-coloring} to obtain a partition
\[
 E_{\nicefrac{1}{2}}(y)=C_1 \, \dot\cup \, C_2 \, \dot\cup \, C_3
\]
such that every shore in $\mathcal L$ is crossed by at least two color classes. For $i=1,2,3$, define
\[
 H_i:=E_1(y)\cup\bigl(E_{\nicefrac{1}{2}}(y)\setminus C_i\bigr).
\]
We claim that each $(V,H_i)$ is 2-edge-connected. It is connected because it contains the connected graph $G_1(y)$. Every nonbridge edge of $G_1(y)$ already lies on a cycle in $G_1(y)$. Every bridge $b$ of $G_1(y)$ corresponds to a shore $S_b\in\mathcal L$; since $E_{\nicefrac{1}{2}}(y)\setminus C_i$ crosses $S_b$, the bridge $b$ lies on a cycle in $(V,H_i)$. Finally, every added edge in $E_{\nicefrac{1}{2}}(y)\setminus C_i$ lies on a cycle because its endpoints are joined by a path in the connected graph $G_1(y)$. Thus $(V,H_i)$ is connected and has no bridge, and therefore is 2-edge-connected.

Every edge of $E_1(y)$ belongs to all three subgraphs. Every edge of $E_{\nicefrac{1}{2}}(y)$ belongs to exactly two of them, because the three color classes partition $E_{\nicefrac{1}{2}}(y)$. Edges with $y_e=0$ belong to none. This gives the claimed coordinatewise bound.
\end{proof}

For disconnected integral support, the proof contracts its connected components and uses the following classical tree-packing theorem to obtain two edge-disjoint spanning trees.

\begin{restatable}[Tutte--Nash-Williams~{\cite[Theorem 1]{NashWilliams1961}},~\cite{Tutte1961}]{theorem}{treepacking}\label{thm:tree-packing}
Every $2k$-edge-connected undirected multigraph contains $k$ pairwise edge-disjoint spanning trees. In particular, every $4$-edge-connected multigraph contains two edge-disjoint spanning trees. Such trees can be found in polynomial time, for example via standard matroid-union algorithms; see, e.g.,~\cite{Schrijver2003}.
\end{restatable}

\begin{proof}
Theorem 1 from \cite{NashWilliams1961} says that an undirected multigraph $G$ has $k$ edge-disjoint spanning trees if and only if every partition $\mathcal{P}$ of $V(G)$ has at least $k(|\mathcal{P}|-1)$ edges joining different parts.

  To apply it, take any partition $\mathcal{P} = \{V_1, \ldots ,V_r\}$ with $r \geq 2$. Since $G$ is $2k$-edge-connected, at least $2k$ edges leave each part. Summing over the parts counts each edge between parts exactly twice. Thus the number of edges between parts is
  \[
    \frac{1}{2} \sum_{i = 1}^r |\delta_G(V_i)| \geq kr \geq k(r-1).
  \]
  The one-part partition satisfies the condition automatically. Taking $k = 2$ gives the two spanning trees in a $4$-edge-connected multigraph.
\end{proof}

The following theorem combines
\cref{lem:connected-half,thm:tree-packing}.
Its proof specializes Azevedo's Lemma 28 to two spanning trees,
using his Lemma 29 to establish the required
$4$-edge-connectivity \cite{Azevedo2024}.

\azevedorounding*

\begin{proof}
If $(V,E_1(y))$ is connected, apply \cref{lem:connected-half} and repeat each of the resulting three subgraphs twice. Their average is at most $\nicefrac{4}{3}\ y \leq \nicefrac{5}{3}\ y$.

Assume therefore that $(V,E_1(y))$ is disconnected. Contract each connected component of $(V,E_1(y))$, retain only the images of the edges in $E_{\nicefrac{1}{2}}(y)$, and delete loops. Denote the resulting multigraph by $G_{\mathrm{half}}$. We first observe that $G_{\mathrm{half}}$ is 4-edge-connected. Indeed, a nonempty proper shore of $G_{\mathrm{half}}$ corresponds to a shore $S$ of $G$ crossed by no edge of $E_1(y)$. All positive edges crossing $S$ therefore have $y$-value $\nicefrac{1}{2}$, and feasibility gives
\[
 2\le y(\delta_G(S))=\frac12|\delta_{G_{\mathrm{half}}}(S)|.
\]
Thus $|\delta_{G_{\mathrm{half}}}(S)|\ge4$.

By \cref{thm:tree-packing}, $G_{\mathrm{half}}$ contains two edge-disjoint spanning trees $F_1,F_2$. We identify their edges with the corresponding edges of $G$ with $y_e = \nicefrac{1}{2}$. For $q\in\{1,2\}$, define $y^{(q)}\in\{0,\nicefrac{1}{2},1\}^E$ by
\[
 y^{(q)}_e:=
 \begin{cases}
  1,&e\in F_q,\\
  y_e,&e\notin F_q.
 \end{cases}
\]
Then $y^{(q)}\ge y$ coordinatewise, so $y^{(q)}\in P_{2\mathrm{EC}}(G)$. Moreover, the integral support $E_1(y)\cup F_q$ is connected because $F_q$ spans the contracted components of $E_1(y)$.

Apply \cref{lem:connected-half} to $y^{(q)}$. For each $q\in\{1,2\}$, this gives three 2-edge-connected spanning subgraphs. Let $a^{(q)}$ denote the coordinatewise average of their incidence vectors. The stronger bounds in \cref{lem:connected-half} imply
\[
 a^{(q)}_e\le
 \begin{cases}
  1,&e\in E_1(y)\cup F_q,\\
  \nicefrac{2}{3},&e\in E_{\nicefrac{1}{2}}(y)\setminus F_q,\\
  0,&y_e=0.
 \end{cases}
\]
Collect the two triples as $H_1, \ldots, H_6$. The average of their incidence vectors is $\nicefrac{1}{2}(a^{(1)} + a^{(2)})$. If $y_e=1$, its average incidence is at most $1\le\nicefrac{5}{3}\ y_e$. 

If $y_e=\nicefrac{1}{2}$, edge-disjointness ensures that $e$
belongs to at most one of $F_1,F_2$. Its average incidence
is therefore at most
\[
 \frac12\left(1+\frac23\right)
 =\frac56=\frac53y_e.
\]
Finally, an edge with $y_e=0$ is never used. Hence
\[
 \frac16\sum_{i=1}^6\chi^{H_i}\le\frac53 y
\]
coordinatewise.

For the weighted statement, let $d\ge0$. Multiplying the coordinatewise inequality by $d_e$ and summing over $e$ gives
\[
 \frac16\sum_{i=1}^6 d(H_i)\le\frac53 d^\top y.
\]
Therefore, at least one of the six subgraphs has cost at most $\nicefrac{5}{3}\ d^\top y$. All constructions used above are polynomial-time: the CJR coloring is polynomial-time, bridge blocks and contractions are elementary, and edge-disjoint spanning trees can be found by standard polynomial-time algorithms.
\end{proof}

\begingroup
\setlength{\emergencystretch}{2em}
\printbibliography
\endgroup
\end{document}